\documentclass[conference]{IEEEtran}
\usepackage{cite}
\usepackage{amsmath,amssymb,amsfonts}
\usepackage{algorithmic}
\usepackage{graphicx}
\usepackage{textcomp}
\usepackage{xcolor}
\usepackage{url}
\usepackage{booktabs}

\def\BibTeX{{\rm B\kern-.05em{\sc i\kern-.025em b}\kern-.08em
    T\kern-.1667em\lower.7ex\hbox{E}\kern-.125emX}}

\begin{document}

\title{MESH: Towards Efficient and Accurate Multi-Hop Retrieval of Enterprise Information for Confidential AI Systems}

\author{
\IEEEauthorblockN{Yusen Fan}
\IEEEauthorblockA{
National University of Singapore\\
yusenfan@u.nus.edu}
\and
\IEEEauthorblockN{Bharadwaj Veeravalli}
\IEEEauthorblockA{
National University of Singapore\\
elebv@nus.edu.sg}
\and
\IEEEauthorblockN{Bharath Ramesh}
\IEEEauthorblockA{
FlintxAI, Singapore\\
bharathr@flintxai.com}
}

\maketitle


\begin{abstract}
Enterprise AI applications often require connecting information that is distributed across multiple confidential documents to third-party AI systems. To mitigate privacy and security risks, we advocate trusted execution environments (TEEs) for protecting this knowledge during Agentic AI processing, but TEEs come with memory constraints and higher latency for retrieval and inference. To this end, we present MESH (Multi-hop Evidence Search over Hierarchies), a semantic retrieval framework for accurate and efficient confidential multi-hop question answering. MESH compiles source documents into linked knowledge pages that retain source references and record how new facts relate to earlier ones. It then summarizes overlapping groups of directly linked pages into navigation summaries, which are indexed with hybrid lexical methods. During inference, the retrieval agent tracks unresolved evidence requirements and uses them to steer bounded iterative search. Each answer claim must resolve to text the agent actually read, and summaries are used only for navigation. We also propose a deployment design in which retrieval runs inside an Intel TDX confidential virtual machine and inference runs on an NVIDIA H100 in confidential-computing mode, with storage keys released only after attestation. On standard benchmarks, such as HotpotQA and 2WikiMultiHopQA, MESH achieves the highest F1 on HotpotQA (0.798) and the highest supporting-page recall on 2WikiMultiHopQA (0.950). It remains competitive with state-of-the-art methods for answer accuracy while reducing average answering time by 31--35\% and retrieval steps by 14--30\%, an important component of resource-constrained TEE-based AI systems.
\end{abstract}

\begin{figure*}[t]
  \centering
\includegraphics[width=\textwidth]{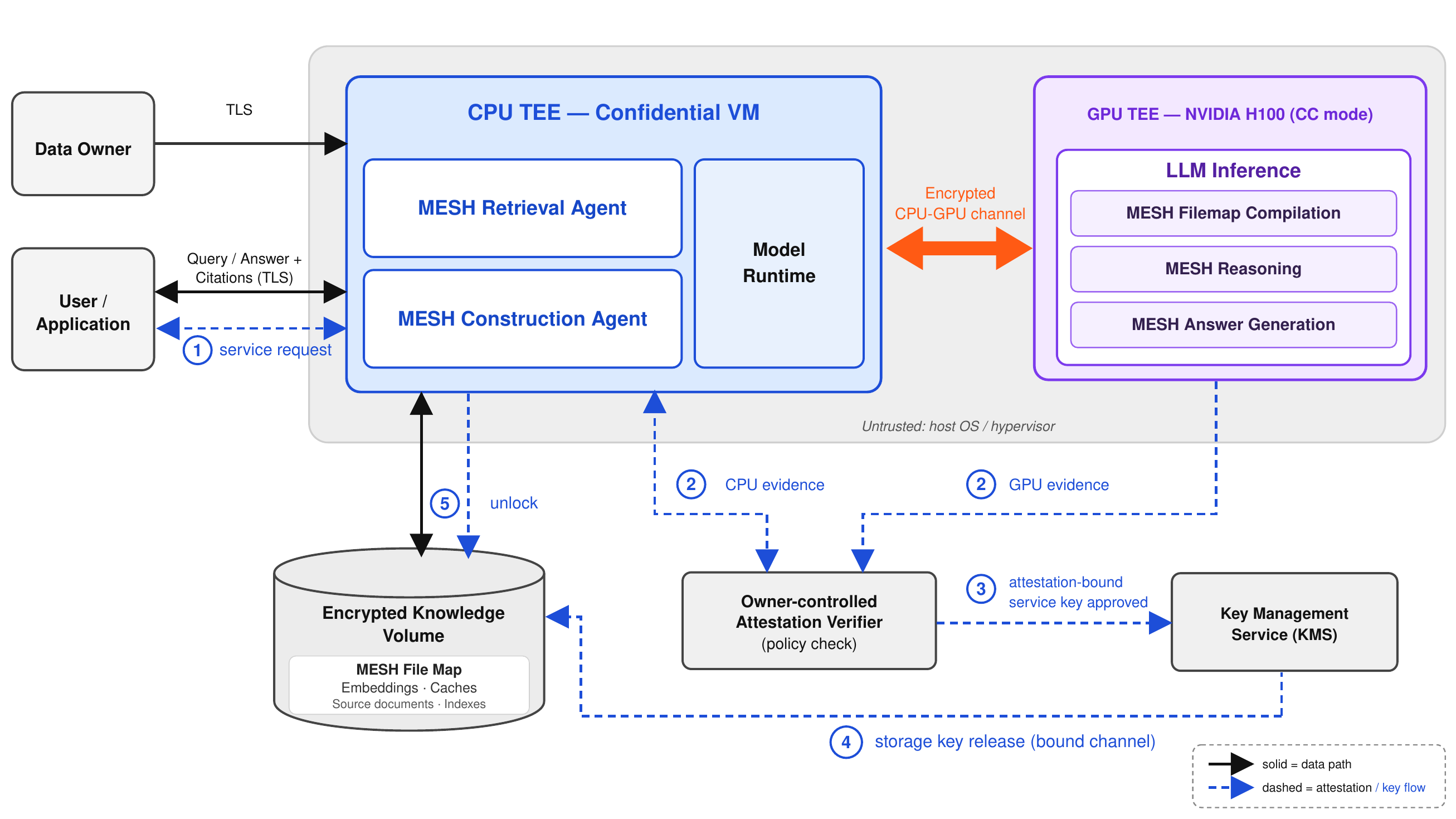}  \caption{Proposed TEE-based deployment of MESH,
integrating a CPU TEE for confidential retrieval,
NVIDIA H100 in Confidential Computing Mode for protected LLM inference,
and attestation-gated key release for secure
access to encrypted knowledge. (1) The user submits a service request.
(2) The CPU and GPU TEEs provide attestation evidence
for verification against the data owner's policy.
(3) Successful attestation authorizes an attestation-bound
service key.
(4) The KMS releases the storage key through a bound channel.
(5) The CPU TEE unlocks the encrypted volume}
  \label{fig:tee-architecture}
\end{figure*}

\section{Introduction}
Enterprises maintain sensitive knowledge across documents such as internal reports, operational procedures, technical specifications, and contractual records \cite{kruschwitz2017enterprise}. Answering questions over these collections requires identifying relevant documents, retrieving supporting evidence, and synthesizing that evidence into a correct answer. This process becomes more challenging for multi-hop questions, where the necessary information is distributed across multiple documents and cannot be obtained from a single passage. For example, determining whether a proposed operational change complies with an internal policy may require connecting requirements in one document with technical details and exceptions recorded elsewhere. The resulting research problem is how to retrieve complete cross-document evidence and generate accurate answers while protecting the underlying enterprise documents from unauthorized disclosure during processing. 

Protecting enterprise knowledge requires addressing external attacks
that exploit vulnerable applications, stolen credentials, or weaknesses
in shared cloud infrastructure to gain unauthorized access to sensitive data \cite{jansen2011cloud}. The established safeguards include authentication and access control, network boundary protection, security monitoring, and encryption of data at rest and in transit \cite{nist2020controls}. However, storage and transport encryption
alone do not protect plaintext once it is decrypted for conventional
processing. If an attacker compromises the operating system or
hypervisor, sensitive application memory may remain exposed despite
these safeguards. When using AI-based retrieval and answer generation, this
risk extends to retrieved passages and intermediate representations
used during third-party cloud AI deployments. This gap motivates the use of trusted
execution environments to complement existing controls with
hardware-supported isolation of sensitive computation from potentially
untrusted hosting and AI components \cite{li2023tee}.

Trusted execution environments (TEEs) provide a foundation for protecting sensitive knowledge during AI inference \cite{sabt2015tee}, among other privacy enhancing technologies \cite{soykan2022pets}. TEEs address the confidentiality of data while it is being processed by making sure the AI model is inside the enclave. Depending on the platform and its threat model, a TEE isolates application code and data from potentially untrusted AI agents and the host environment, including privileged system software. Remote attestation can additionally provide evidence about the identity and configuration of the execution environment before sensitive data is released~\cite{li2023tee}. These capabilities make TEEs a suitable foundation for confidential enterprise retrieval. However, maintaining confidentiality requires protecting both source documents and their derived representations throughout the pipeline, from document ingestion and embedding generation to indexing, retrieval, and answer generation.
\par
Large language models (LLMs) sitting inside TEEs can support enterprise question answering
by interpreting queries and synthesizing retrieved evidence into
natural-language answers \cite{gao2024rag}. This setup
makes it possible to run LLM inference within a protected CPU--GPU
environment, as demonstrated by evaluations of modern CPU TEEs and
NVIDIA H100 confidential GPUs \cite{chrapek2025confidential}.
In deployments
using short-lived CVMs, source documents, embeddings, and indexes can
therefore be persisted in encrypted external storage and loaded into
the trusted environment when needed. Following an attestation-gated
key-release design, decryption keys can be provisioned only after the
execution environment satisfies the owner's verification policy
\cite{nvidia2026confidential}. Embeddings require protection alongside
source documents: they are not encrypted representations, and
embedding-inversion attacks can recover sensitive information from
them \cite{morris2023embeddings}. Resource constraints also remain
relevant, since model weights and inference key--value caches consume
substantial memory, while longer input sequences increase cache
requirements \cite{kwon2023efficient}. These considerations motivate
a retrieval architecture that maintains persistent encrypted knowledge
outside individual compute instances while performing evidence
processing and answer generation within the trusted boundary.
\par

Confidential execution does not, by itself, resolve the difficulties of accurate and efficient multi-hop retrieval. Locating individually relevant passages is insufficient when an answer depends on several connected pieces of evidence. Retrieving too little information may omit a necessary reasoning step, whereas retrieving a large volume of loosely related content increases processing cost and can obscure the evidence needed for the answer. Iterative retrieval can address missing information, but additional model calls and retrieval rounds also increase end-to-end latency, especially in TEE-based environments. When retrieval and inference are distributed across CPU and confidential GPU environments, the system must also maintain an appropriate trust boundary across those components and protect data exchange between them ~\cite{nvidia2026confidential}. The challenge therefore concerns both the organization of knowledge and the coordination of retrieval within a confidential processing pipeline.

Existing approaches address different aspects of this problem. Retrieval-augmented generation (RAG) combines external knowledge retrieval with language-model generation, providing a framework for answering questions using document collections~\cite{gao2024rag}. Approximate nearest neighbor (ANN) search accelerates the retrieval of nearby vectors in an embedding space~\cite{andoni2018ann}, while lexical methods such as BM25 ~\cite{robertson2009bm25} provide complementary signals based on term matching. However, efficient similarity search does not necessarily recover all evidence required for a multi-hop answer. The Linked knowledge organization offers another approach: LLM Wiki proposal describes how an LLM can transform source documents into a persistent collection of interlinked Markdown pages, including entity pages, concept pages, and synthesized summaries~\cite{karpathy2026wiki}. This structure organizes knowledge across documents and preserves connections that can be reused when answering subsequent questions. These approaches motivate the investigation of a filemap-based structure that makes cross-document relationships explicit while retaining access to the underlying evidence. In this work, we examine how such a structure can support multi-hop retrieval within a TEE-based system.

We propose MESH, a confidential enterprise knowledge retrieval system that enables organizations to securely manage and query sensitive information using AI (Fig.~\ref{fig:tee-architecture}). From an enterprise perspective, the system allows data owners to maintain control over their confidential documents while providing authorized users with AI-powered knowledge access. Before sensitive information becomes accessible, the system verifies the confidential computing environment (Step 1), validates its compliance with the data owner's security policy (Step 2), and authorizes the release of encryption keys (Step 3). Once the encrypted knowledge repository is unlocked (Step 4) and the approved AI model is verified (Step 5), users can submit natural-language questions and receive answers supported by references to the original documents (Step 6). Behind this workflow, MESH organizes enterprise knowledge into interconnected representations and retrieves relevant evidence across multiple documents to support complex questions. By combining confidential execution with efficient evidence retrieval, MESH aims to provide enterprises with a practical approach to using AI over sensitive knowledge without exposing plaintext data to the untrusted hosting environment.

\section{Related Work}
\label{sec:related_work}

Our work builds on three complementary research areas that support confidential enterprise question answering: secure knowledge processing, structured information retrieval, and evidence-grounded multi-hop reasoning. Together, these areas address how enterprises can protect sensitive documents while enabling AI systems to retrieve and connect information across multiple sources.

\noindent\textbf{Confidential Computing for Retrieval and Generation.}
Enabling AI access to sensitive enterprise knowledge requires protecting information throughout retrieval and inference. SGX-IR~\cite{shaon2020sgxir} uses Intel SGX to protect encrypted-index construction and support privacy-preserving retrieval, while Supercharging Federated Intelligence Retrieval~\cite{stripelis2026federated} protects cross-silo aggregation and generation within an attested confidential environment. However, these approaches primarily address individual aspects of secure retrieval or federated inference rather than an integrated enterprise knowledge workflow. MESH extends this direction through a proposed confidential CPU--GPU architecture that combines attestation-controlled access to encrypted documents, protected knowledge processing, and AI inference. This design aims to allow enterprises to query sensitive information without exposing plaintext to the untrusted hosting environment.

\noindent\textbf{Retrieval-Augmented Generation and Structured Retrieval.}
Once enterprise knowledge becomes securely accessible, the system must efficiently locate information relevant to user queries. Retrieval-augmented generation (RAG)~\cite{lewis2020rag} grounds language-model responses in retrieved documents, while BM25~\cite{robertson2009bm25} and dense retrieval~\cite{karpukhin2020dense} support lexical and semantic matching. RAPTOR~\cite{sarthi2024raptor} organizes documents into hierarchical summaries, whereas GraphRAG~\cite{edge2024graphrag} uses entity relationships and community summaries to support broader reasoning. However, these approaches do not directly combine linked knowledge pages, overlapping navigation summaries, and agent-directed evidence acquisition. MESH integrates these capabilities to organize enterprise documents into interconnected knowledge representations and guide retrieval across related sources. By combining hybrid retrieval with hierarchical navigation, the system aims to locate relevant evidence efficiently while preserving access to the original documents.

\noindent\textbf{Knowledge Compilation and Multi-Hop Reasoning.}
For enterprise questions requiring information from multiple documents, locating relevant sources alone may not provide sufficient evidence for a reliable answer. The LLM Wiki proposal~\cite{karpathy2026wiki} motivates organizing documents into persistent, interconnected knowledge pages, while LLM-Wiki~\cite{ming2026llmwiki} implements structured Wiki construction and agent-driven navigation. IRCoT~\cite{trivedi2023ircot} further demonstrates the value of interleaving retrieval with reasoning. Building on these approaches, MESH combines incremental knowledge compilation with explicit evidence-gap tracking and claim-level citation validation. Unlike methods that primarily emphasize knowledge navigation or iterative retrieval, MESH verifies that generated claims are supported by evidence actually accessed during execution. This enables enterprises to update their knowledge collections while maintaining traceable connections between AI-generated answers and their original supporting documents.


\section{Method}
\label{sec:method}

\subsection{Overview}

\begin{figure*}[t]
\centering
\includegraphics[width=\textwidth]{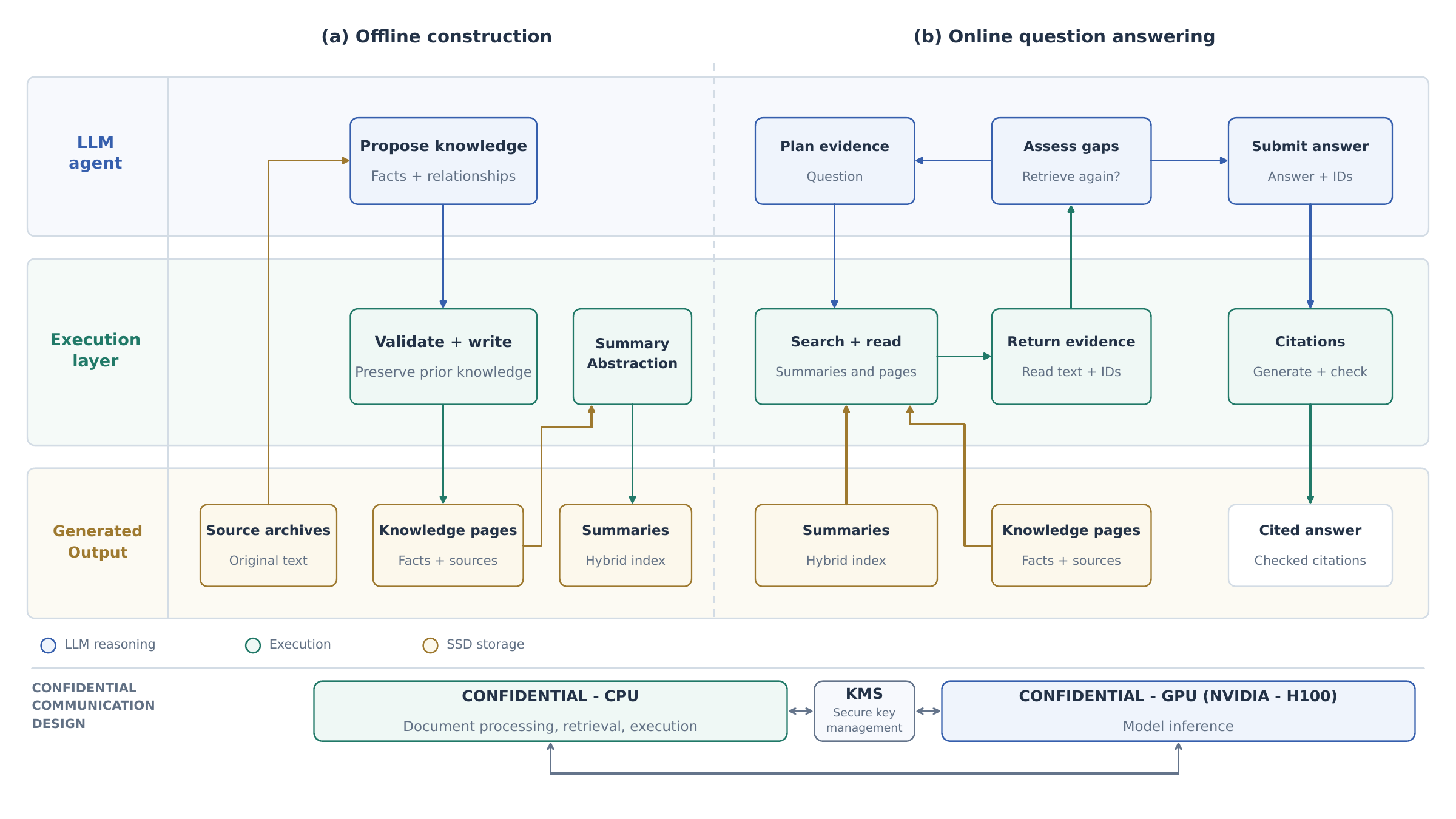}
\caption{System overview of MESH. (a) Offline construction transforms archived sources into validated knowledge pages and navigation summaries. (b) Online question answering alternates evidence planning, search and reading, and gap assessment before submitting an answer with evidence identifiers for citation generation and checking. The lower panel shows the proposed confidential CPU--GPU deployment with key management.}
\label{fig:system-overview}
\end{figure*}

As illustrated in Fig.~\ref{fig:tee-architecture}, we first present a high-level overview of the proposed confidential computing architecture, where MESH operates within a trusted execution environment to enable secure enterprise knowledge retrieval and AI inference. Fig.~\ref{fig:system-overview} further details the internal workflow of MESH (Multi-hop Evidence Search over Hierarchies), a semantic retrieval framework that separates offline knowledge construction from online question answering. MESH organizes document knowledge into three layers: source archives preserve the original content, linked knowledge pages consolidate facts with source references, and navigation summaries provide a higher-level view for locating relevant evidence. For this paper, we have implemented MESH outside the TEE boundaries for prototyping purposes. 

During offline construction (Fig.~\ref{fig:system-overview}(a)), source documents are archived and compiled into knowledge pages that contain facts, source references and explicit links to related pages. Updates preserve earlier knowledge while incorporating new information. MESH then forms overlapping groups of linked pages, generates navigation summaries, and builds a hybrid BM25 and dense index over these summaries.

During online question answering (Fig.~\ref{fig:system-overview} (b)),the retrieval agent identifies the information needed to answer the question and uses summary retrieval to locate candidate knowledge pages. It reads these pages and, when necessary, their original sources, and then uses remaining evidence gaps to guide subsequent searches. The evidence identifiers connect the final answer to the text returned during reading. Summaries guide navigation, while answer evidence comes from the knowledge pages and source passages actually read.

MESH combines relationship-guided navigation, explicit tracking of missing evidence, and bounded iterative retrieval. In the proposed confidential deployment, document processing and information retrieval execute inside an Intel TDX confidential virtual machine, while model inference runs on an NVIDIA H100 in confidential-computing mode. file-map pages and indexes are persisted in encrypted storage and loaded into the protected environment when needed.

\subsection{Source-Preserving File-map Compilation}

\subsubsection{Archiving and page selection} Facts about the same entity or policy often appear in different documents. We compile them into reusable knowledge pages while retaining their sources. Each processed document is archived under its SHA-256 content hash. Changed content creates a new archive entry.

For each batch of documents, a selection model receives the new documents and the existing page catalog. It selects relevant pages to update or link. The system reads these pages and their cited source documents before generating changes. 

\subsubsection{Generation and validation} The LLM  receives the document batch, selected pages, existing evidence, and allowed page types. It proposes page metadata, facts, source references, and related-page links.

Before writing knowledge pages, the execution layer validates page paths, required fields, source references, relationship targets, and incremental update records. Each fact must cite at least one supplied source and every input document must be cited in the proposal. Existing pages can be updated only if their contents were provided to the model.

Rejected proposals receive validation feedback for up to two corrective retries. If proposal validation still fails for a multi-document batch, the system retries its documents individually. Accepted proposals are rendered as Markdown, and successful document versions are recorded for reuse. These checks enforce structural consistency and source-reference integrity.

\subsubsection{Incremental preservation} New documents may add information, revise a policy, or conflict with earlier statements. The system preserves earlier facts and appends new ones. Each new fact on an existing page records its relation to prior knowledge: addition, elaboration, temporal update, correction, or conflict.

The record includes a reason, related earlier fact identifiers and a source-supported validity time when available. This lets earlier and newer statements coexist without losing their sources. The resulting linked pages provide the input to summary construction and later evidence reading.


\subsection{Relationship-Guided Hybrid Navigation}

\subsubsection{Overlapping page groups}
Supporting evidence may span several knowledge pages. To expose related information together, MESH forms a group around each knowledge page and its directly linked pages:

\begin{equation}
G_p=\{p\}\cup R(p),
\tag{1}
\end{equation}

where $p$ denotes a knowledge page, $R(p)$ is the set of existing pages referenced through its explicit Related Pages links, and $G_p$ is the resulting group. In other words, each group contains a starting page and all pages directly linked from it, allowing related information to be considered together.

\begin{equation}
G_0=\{G_1,G_2,\ldots,G_p\}
\tag{2}
\end{equation}

Different knowledge pages may generate identical or overlapping candidate groups. To avoid redundant navigation summaries, MESH first collects all unique candidate groups into a set \(G_0\), as shown in Eq. (2). It then removes groups that are entirely contained in other candidate groups, retaining only non-redundant groups in the final set \(G\), as defined in Eq. (3).

\begin{equation}
G=
\left\{
G_i\in G_0
\;\middle|\;
G_i \text{ is not contained in any other group in } G_0
\right\}
\tag{3}
\end{equation}

For example, if the candidate groups are \(\{A,B\}\), \(\{A,B,C\}\), and \(\{A,B,C,D\}\), only \(\{A,B,C,D\}\) is retained. However, \(\{A,B,C\}\) and \(\{A,B,D\}\) are both retained when neither contains the other. This preserves distinct contexts around shared pages while avoiding redundant groups. Grouping uses direct links rather than recursively merging all connected pages.

The LLM writes a navigation summary for each multi-page group. Singleton summaries are generated directly from their pages. The execution layer fixes membership and adds page links. A summary is used only when its membership and content fingerprint match the loaded filemap repository snapshot.

\subsubsection{Hybrid retrieval}
Enterprise queries contain both exact terms and paraphrased descriptions. MESH therefore combines BM25, which identifies summaries containing relevant terms, with dense retrieval, which identifies summaries with similar semantic meaning. Long summaries are divided into consecutive chunks to support embedding-based comparison. The dense similarity score between a query and a summary is defined as:

\begin{equation}
D(q,s)=\max_j e(q)^{\mathsf T}e(c_{s,j}),
\tag{4}
\end{equation}

where $q$ denotes the user query, $s$ is a navigation summary, and $c_{s,j}$ represents the $j$-th text chunk of summary $s$. The function $e(\cdot)$ converts text into a normalized numerical embedding vector, and the superscript $\mathsf{T}$ denotes vector transposition. Since the embeddings are normalized, their dot product measures cosine similarity, indicating how closely the query and chunk match in semantic meaning. The $\max_j$ operation selects the highest similarity across all chunks, so a summary is scored according to its most relevant section rather than its entire content.

BM25 and dense retrieval produce separate ranked lists of summaries. MESH combines these rankings using reciprocal rank fusion (RRF):

\begin{equation}
F(q,s)=
\sum_{\ell\in\{\mathrm{BM25},\mathrm{dense}\}}
\frac{1}{k+\operatorname{rank}_{\ell}(s)}.
\tag{5}
\end{equation}

Here, $F(q,s)$ is the combined relevance score of summary $s$ for query $q$. The symbol $\ell$ denotes either the BM25 or dense retrieval method. The function $\operatorname{rank}_{\ell}(s)$ gives the position of summary $s$ in the corresponding list, with rank 1 being the most relevant. The constant $k$ controls how strongly ranking positions influence the combined score. Each method contributes a larger score for higher-ranked summaries, and a summary appearing in both lists receives contributions from both. Consequently, summaries consistently ranked highly across lexical and semantic retrieval are prioritized.

Returned results are limited by count, and each result includes member-page links for the next reading step. Unambiguous title or alias matches can also lead directly to pages. Directory browsing remains available when summaries miss useful content.

The hybrid index contains navigation summaries, not the full source archive. Summary text and retrieval scores guide selection; they do not provide final answer evidence.

\subsection{Evidence-State Multi-Hop Acquisition}

\subsubsection{Tracking missing evidence}
A relevant page may support only one part of a multi-hop answer. To determine what information has already been found and what remains missing, the retrieval agent maintains a set of evidence requirements at each retrieval step:

\begin{equation}
\mathcal{R}_t
=
\left\{
(r_j,u_{t,j},z_{t,j},I_{t,j})
\right\}_{j=1}^{m_t},
\qquad t=1,\ldots,T.
\tag{6}
\end{equation}

Here, \(T\) denotes the maximum number of retrieval steps, and \(m_t\) denotes the number of evidence requirements maintained at step \(t\), which may vary as requirements are updated. Each requirement is represented by four components: \(r_j\) is its unique identifier, \(u_{t,j}\) describes the information needed, \(z_{t,j}\) indicates whether the requirement is unresolved or supported, and \(I_{t,j}\) contains the identifiers of evidence selected to support it. The index \(j\) distinguishes individual requirements, while \(t\) identifies the retrieval step at which their states are recorded. In practical terms, the agent maintains a checklist of information needed to answer the question, records which items have supporting evidence, and uses unresolved items to determine what to search for next. Requirements are updated by their identifiers, while entries not included in an update retain their previous states.

The retrieval agent reads candidate pages and uses unresolved requirements to guide further retrieval. For bridge questions, an intermediate entity found in evidence can become the next query. For comparison questions, the agent gathers evidence for both entities. Knowledge pages can support answers directly; source passages are read when more detail or verification is needed.

\subsubsection{Evidence identifiers and citations} Each actual read registers citable text for the current question. An evidence identifier maps to an exact quotation, content version, and page offsets or source line numbers. Truncated reads register only the delivered text. Summaries, directory listings, and relationship descriptions are navigation material.

The agent submits claims using these identifiers. The execution layer resolves them into citations. A factual answer requires at least one recorded requirement, support for every recorded requirement, and an evidence chain covering all their identifiers. Each claim must refer to a known requirement, and every selected evidence identifier must match text delivered during reading.

Rejected submissions return feedback to the same agent, which gathers additional information by following the existing evidence chain and exploring related materials. This process continues until the agent determines that the evidence is sufficient to provide an answer or that it cannot find the correct answer, in which case it returns unknown.

\subsubsection{Controlling retrieval cost} Repeated search and model calls increase latency. We prepare and cache summary embeddings, pre-read a small page batch, and provide a combined search-and-read operation. This operation returns candidate navigation and selected page evidence together, avoiding an intervening model round. Requirement updates can also accompany answer submission.

Adaptive retrieval scales the number of returned summaries and the token budget with the number of unresolved requirements, up to their configured limits. Later searches exclude summaries already seen, and the combined operation also excludes pages already read. If a search returns no new summaries, the next search retrieves more candidates. Continuation offsets allow further reading of truncated pages.

The controller bounds each question by tool operations, model turns, returned tokens, and optionally elapsed time, charging failed calls and rejected submissions as well. The final operation is reserved for answer submission, and the agent returns unknown if the budget is exhausted first.


\section{Experiments}

\subsection{Experiment Setup}

MESH is designed to support retrieval over enterprise knowledge, where information is distributed across internal reports, operational documents, technical specifications, and other organizational records. Unlike publicly available knowledge collections, enterprise documents frequently contain commercially sensitive, proprietary, or confidential information. Their use in external research evaluation therefore requires appropriate data-sharing agreements, security reviews, and assurances regarding data protection. In the absence of an enterprise deployment or pilot partnership, obtaining representative real-world enterprise datasets for experimental evaluation remains challenging.

To evaluate the core retrieval capabilities of MESH under reproducible conditions, we therefore use two established multi-hop question-answering benchmarks, HotpotQA~\cite{yang2018hotpotqa} and 2WikiMultiHopQA~\cite{ho2020constructing}. Although these datasets are constructed from Wikipedia rather than proprietary enterprise documents, they provide controlled collections of information distributed across multiple documents. Their multi-hop question structures allow us to examine whether relationship-guided navigation and explicit tracking of missing evidence help the retrieval agent recover supporting information while limiting retrieval effort and answering latency. We consider this evaluation a preliminary assessment of the retrieval architecture, rather than a substitute for evaluation on real enterprise knowledge.

HotpotQA~\cite{yang2018hotpotqa} contains crowdsourced questions grounded in Wikipedia articles. Its two main question types are bridge questions, which connect evidence through an intermediate entity, and comparison questions, which require comparing information about different entities. It provides sentence-level supporting facts, enabling evaluation of both answer correctness and supporting evidence. These characteristics make it suitable for evaluating evidence retrieval and integration across documents.

2WikiMultiHopQA~\cite{ho2020constructing} combines unstructured Wikipedia text with structured knowledge from Wikidata. It includes four question types: comparison, inference, compositional, and bridge comparison. A distinguishing feature is its explicit reasoning-path annotations, represented as subject--relation--object triples. Questions are constructed using templates and logical rules designed to require multiple reasoning steps, providing a complementary benchmark for evaluating cross-document evidence integration.

We use the first 500 questions from the HotpotQA distractor development set and the first 100 questions from the 2WikiMultiHopQA development set, preserving their original order rather than randomly sampling questions. All methods are evaluated on the same question subsets. For each dataset, we construct a shared source corpus from the union of the context paragraphs associated with the selected questions, including both supporting and distractor paragraphs. Sentences within each paragraph are concatenated in their original order, and duplicate paragraphs are removed based on exact title--text pairs. Each question is answered using this shared corpus rather than only its individually supplied context. Our experiments therefore evaluate retrieval over dataset-provided corpora rather than over the full Wikipedia collection. Gold answers and supporting annotations are not provided to the construction or question-answering models.

All evaluated methods use GLM-5.2 as their language model. For MESH, it is used for offline knowledge construction and online agent execution. For retrieval-based baselines, it generates answers from retrieved evidence. Wherever dense embeddings are required, we use Qwen3-Embedding-8B with 4,096-dimensional representations.

Future evaluation will extend this benchmark-based assessment to real enterprise document collections through pilot deployments with participating organizations. Such evaluations will allow us to examine MESH under practical enterprise conditions, including heterogeneous document formats, evolving organizational knowledge, proprietary terminology, and confidentiality requirements.

\subsection{Implementation Details}
We compare the proposed method with LLM-Wiki~\cite{ming2026llmwiki},
Dense~\cite{karpukhin2020dense}, and BM25~\cite{robertson2009bm25}.
All methods use the same source corpora and answer-generation model,
allowing the comparison to examine differences in knowledge
organization and evidence acquisition.
\begin{itemize}
    \item \textbf{LLM-Wiki}
It compiles source documents into structured Wiki pages with bidirectional links. During online question answering, an agent searches, reads, and follows links to gather evidence, treating retrieval as an iterative reasoning process. The original method also incorporates an Error Book that records recurring structural and semantic errors and converts them into constraints for subsequent construction and repair. For a controlled comparison, we use GLM-5.2 for Wiki construction and online agent execution, including a maximum of 15 tool operations.

\item \textbf{Dense}
This baseline divides source documents into chunks size of 256 and queries are encoded using Qwen3-Embedding-8B with 4,096 dimensions. For each question, the retriever selects the top five chunks by embedding similarity, and GLM-5.2 generates an answer using these chunks as context. Retrieval is performed once using the original question, without subsequent retrieval based on intermediate evidence.
\item \textbf{BM25}
This baseline uses lexical retrieval to rank source evidence according to BM25 scores. The top five results are supplied to GLM-5.2 for answer generation. It provides a sparse-retrieval comparison for assessing the effectiveness of exact term matching.
\end{itemize}

\textbf{MESH Configuration}
Our method retrieves navigation summaries formed from overlapping groups of linked knowledge pages. BM25 and dense rankings are combined using reciprocal rank fusion (RRF). The agent then reads the corresponding knowledge pages and, when needed, original source passages. Navigation summaries guide retrieval but are not accepted as final answer evidence.

The implementation uses BM25 parameters $k_1=1.5$ and $b=0.75$, with an RRF constant of 60. Its default configuration considers 20 candidates from each retriever and returns up to five summaries per search, subject to token limits and adaptive retrieval. Long summaries are split into consecutive chunks of up to 6,000 tokens for embedding. Dense retrieval uses cosine similarity over normalized vectors.

The default latency configuration pre-reads up to two knowledge pages and allows 15 tool operations per question. Summary responses and knowledge-page reads each have a 4,000-token budget. A cooperative question-level time budget of 120 seconds is applied. Document embeddings are cached, and the prepared summary index is loaded or constructed before question processing.

\subsection{Evaluation Metrics}

\begin{table}[t]
    \centering
    \caption{Answer quality on HotpotQA and 2WikiMultiHopQA.
    SP Recall denotes supporting-page recall.
    Higher is better; best results are bolded.}
    \label{tab:answer-quality}
    \small
    \renewcommand{\arraystretch}{1.15}
    \setlength{\tabcolsep}{4pt}

    \begin{tabular}{@{}lccc@{}}
        \toprule
        Method
        & F1 $\uparrow$
        & EM $\uparrow$
        & SP Recall $\uparrow$ \\
        \midrule

        \multicolumn{4}{@{}l}{\textbf{HotpotQA}} \\
        \addlinespace[3pt]
        BM25~\cite{robertson2009bm25}
        & 0.5290 & 0.4200 & 0.7300 \\
        Dense~\cite{karpukhin2020dense}
        & 0.6690 & 0.5200 & \textbf{0.8837} \\
        LLM\_WIKI~\cite{ming2026llmwiki}
        & 0.7730 & 0.6200 & 0.8360 \\
        MESH (Ours)
        & \textbf{0.7976} & \textbf{0.6400} & 0.8800 \\

        \midrule
        \multicolumn{4}{@{}l}{\textbf{2WikiMultiHopQA}} \\
        \addlinespace[3pt]
        BM25~\cite{robertson2009bm25}
        & 0.3500 & 0.3200 & 0.6900 \\
        Dense~\cite{karpukhin2020dense}
        & 0.3600 & 0.3000 & 0.7775 \\
        LLM\_WIKI~\cite{ming2026llmwiki}
        & \textbf{0.8200} & \textbf{0.7500} & 0.8900 \\
        MESH (Ours)
        & 0.8140 & 0.7200 & \textbf{0.9500} \\

        \bottomrule
    \end{tabular}
\end{table}

We evaluate answer quality, evidence coverage, and online retrieval efficiency using the metrics reported in Tables~\ref{tab:answer-quality} and~\ref{tab:retrieval-efficiency}.

\textbf{Answer and evidence quality:} Exact Match (EM) measures exact agreement between normalized predicted and reference answers, while token-level F1 measures their token overlap. Normalization includes lowercasing, removing articles and punctuation, and collapsing whitespace. Supporting-page recall (SP Recall) measures the proportion of gold supporting pages retrieved, averaged across questions, without evaluating sentence-level evidence or reasoning correctness.

\begin{table}[t]
    \centering
    \caption{Retrieval efficiency on HotpotQA and 2WikiMultiHopQA.
    All metrics are averages.
    Lower is better; best results are bolded.}
    \label{tab:retrieval-efficiency}
    \small
    \renewcommand{\arraystretch}{1.15}
    \setlength{\tabcolsep}{4pt}

    \begin{tabular}{@{}lccc@{}}
        \toprule
        Method
        & \shortstack{Retrieval\\Steps $\downarrow$}
        & \shortstack{Pages\\Read $\downarrow$}
        & \shortstack{Answering\\Time (s) $\downarrow$} \\
        \midrule

        \multicolumn{4}{@{}l}{\textbf{HotpotQA}} \\
        \addlinespace[3pt]
        BM25~\cite{robertson2009bm25}
        & \textbf{1.00} & 4.99 & 5.75 \\
        Dense~\cite{karpukhin2020dense}
        & \textbf{1.00} & 4.95 & \textbf{3.23} \\
        LLM\_WIKI~\cite{ming2026llmwiki}
        & 5.25 & 2.79 & 10.80 \\
        MESH (Ours)
        & 3.66 & \textbf{2.58} & 7.41 \\

        \midrule
        \multicolumn{4}{@{}l}{\textbf{2WikiMultiHopQA}} \\
        \addlinespace[3pt]
        BM25~\cite{robertson2009bm25}
        & \textbf{1.00} & 4.75 & \textbf{1.80} \\
        Dense~\cite{karpukhin2020dense}
        & \textbf{1.00} & 4.50 & 2.62 \\
        LLM\_WIKI~\cite{ming2026llmwiki}
        & 4.47 & 2.81 & 9.23 \\
        MESH (Ours)
        & 3.86 & \textbf{2.76} & 6.00 \\

        \bottomrule
    \end{tabular}
\end{table}

\textbf{ Online retrieval efficiency:} Retrieval Steps counts retrieval operations, Pages Read measures the number of evidence pages accessed, and Answering Time measures end-to-end online processing time, including retrieval and inference but excluding offline construction and indexing. Lower values indicate greater efficiency, provided answer quality and evidence coverage are maintained.

\subsection{Results}
\label{sec:result}

MESH demonstrates a clear improvement in retrieval efficiency over LLM-Wiki, its closest architectural baseline, while maintaining competitive or superior answer quality across both benchmarks.

On HotpotQA, MESH outperforms LLM-Wiki in F1 (0.7976 vs. 0.7730) and EM (0.6400 vs. 0.6200), achieving the highest answer accuracy among all evaluated methods. At the same time, it reduces retrieval steps by 30.3\%, pages read by 7.5\%, and answering time by 31.4\%.

On 2WikiMultiHopQA, MESH improves supporting-page recall from 0.8900 to 0.9500, a 6.0 percentage-point gain over LLM-Wiki, while reducing retrieval steps by 13.6\%, pages read by 1.8\%, and answering time by 35.0\%. These improvements come with a modest reduction in F1 (0.8140 vs. 0.8200) and EM (0.7200 vs. 0.7500).

Unlike single-pass BM25 and dense retrieval, which achieve lower latency at the cost of substantially weaker answer accuracy, MESH preserves iterative evidence acquisition while reducing its overhead. These results suggest that structured navigation summaries and evidence-guided retrieval can improve the efficiency of semantic retrieval framework multi-hop question answering without sacrificing overall answer quality, making MESH particularly suitable for resource-constrained confidential environments.

\subsection{Ablation Study: Impact of Summary Navigation}
\label{sec:ablation_summary}

To evaluate the effectiveness of the summary navigation
mechanism, we conducted an ablation study on 500 questions from the HotpotQA dataset. We compare two
configurations: (1) the proposed system with summary
navigation enabled, and (2) a baseline configuration
without summary navigation.

Both configurations are evaluated using answer quality
metrics, including F1 score and Exact Match (EM), as
well as retrieval efficiency metrics, including the
average number of retrieval steps and pages read per
question.

\begin{table}[t]
\centering
\caption{Ablation Study of Summary Navigation on 500 HotpotQA Questions}
\label{tab:summary_ablation}
\begin{tabular}{lcc}
\hline
\textbf{Metric} &
\textbf{Without Summary} &
\textbf{With Summary} \\
\hline
F1 Score             & 0.7155 & \textbf{0.7976} \\
Exact Match (EM)     & 0.5700 & \textbf{0.6400} \\
Avg. Retrieval Steps & 3.85   & \textbf{3.66}   \\
Avg. Pages Read      & \textbf{1.86} & 2.58 \\
\hline
\end{tabular}
\end{table}

As shown in Table~\ref{tab:summary_ablation},
enabling summary navigation significantly improves answer quality,
increasing the F1 score from 0.7155 to 0.7976
and the Exact Match (EM) score from 0.5700 to
0.6400, corresponding to relative improvements
of 11.47\% and 12.28\%, respectively.

Furthermore, summary navigation reduces the
average number of retrieval steps from 3.85 to
3.66, indicating more efficient navigation
toward relevant evidence. However, the average
number of pages read increases from 1.86 to
2.58, suggesting that summary-guided navigation
encourages broader evidence exploration.

Overall, these findings indicate that summary
navigation improves answer accuracy significantly and
reduces retrieval steps, at the cost of reading
slightly more pages per question.

\section{Conclusion}

This paper presented MESH, a semantic retrieval framework for reliable multi-hop
question answering over confidential enterprise knowledge. Its key
contributions are structured knowledge organization, evidence-guided
retrieval, and claim-level citation validation, alongside a proposed
confidential CPU--GPU deployment architecture. Evaluation on HotpotQA
and 2WikiMultiHopQA demonstrates the effectiveness of MESH in
multi-hop question answering. In particular, the ablation study shows
that navigation summaries improve F1 from 0.7155 to 0.7976 and
Exact Match from 0.5700 to 0.6400, highlighting the value of
structured navigation for locating distributed evidence. These findings
suggest that combining persistent knowledge organization with
evidence-aware retrieval can improve answer accuracy and traceability.
However, several promising directions can further extend and strengthen MESH, 
the evaluation remains limited to benchmark datasets, and
the confidential deployment has not yet been implemented in TEE-based CPU-GPU settings for enterprises. Future work will focus on broader
real-world evaluation and enterprise-grade confidential deployment.

\bibliographystyle{IEEEtran}
\bibliography{references}

@misc{li2023tee,
  author = {Li, Xiaoguo and Zhao, Bowen and Yang, Guomin and Xiang, Tao and Weng, Jian and Deng, Robert H.},
  title = {A Survey of Secure Computation Using Trusted Execution Environments},
  year = {2023},
  howpublished = {arXiv:2302.12150},
  doi = {10.48550/arXiv.2302.12150},
  url = {https://arxiv.org/abs/2302.12150}
}

@misc{gao2024rag,
  author = {Gao, Yunfan and Xiong, Yun and Gao, Xinyu and Jia, Kangxiang and Pan, Jinliu and Bi, Yuxi and Dai, Yi and Sun, Jiawei and Wang, Meng and Wang, Haofen},
  title = {Retrieval-Augmented Generation for Large Language Models: A Survey},
  year = {2024},
  howpublished = {arXiv:2312.10997},
  note = {First submitted December 2023; revised March 2024},
  doi = {10.48550/arXiv.2312.10997},
  url = {https://arxiv.org/abs/2312.10997v5}
}

@misc{andoni2018ann,
  author = {Andoni, Alexandr and Indyk, Piotr and Razenshteyn, Ilya},
  title = {Approximate Nearest Neighbor Search in High Dimensions},
  year = {2018},
  howpublished = {arXiv:1806.09823},
  doi = {10.48550/arXiv.1806.09823},
  url = {https://arxiv.org/abs/1806.09823}
}

@misc{karpathy2026wiki,
  author = {Karpathy, Andrej},
  title = {{LLM Wiki}: A Pattern for Building Personal Knowledge Bases Using {LLMs}},
  year = {2026},
  month = apr,
  howpublished = {GitHub Gist},
  note = {Accessed: October 11, 2026},
  url = {https://gist.github.com/karpathy/442a6bf555914893e9891c11519de94f}
}

@inproceedings{shaon2020sgxir,
  title = {{SGX-IR}: Secure Information Retrieval with Trusted Processors},
  author = {Shaon, Fahad and Kantarcioglu, Murat},
  booktitle = {Data and Applications Security and Privacy XXXIV},
  pages = {367--387},
  year = {2020},
  publisher = {Springer International Publishing},
  address = {Cham, Switzerland},
  series = {Lecture Notes in Computer Science},
  volume = {12122},
  note = {34th Annual IFIP WG 11.3 Conference, DBSec 2020},
  url = {https://www.shaon.dev/assets/files/research/sgx-ir-paper.pdf}
}

@article{robertson2009bm25,
  title = {The Probabilistic Relevance Framework: {BM25} and Beyond},
  author = {Robertson, Stephen and Zaragoza, Hugo},
  journal = {Foundations and Trends in Information Retrieval},
  volume = {3},
  number = {4},
  pages = {333--389},
  year = {2009},
  doi = {10.1561/1500000019},
  url = {https://doi.org/10.1561/1500000019}
}

@inproceedings{lewis2020rag,
  title = {Retrieval-Augmented Generation for Knowledge-Intensive {NLP} Tasks},
  author = {Lewis, Patrick and Perez, Ethan and Piktus, Aleksandra and Petroni, Fabio and Karpukhin, Vladimir and Goyal, Naman and K{\"u}ttler, Heinrich and Lewis, Mike and Yih, Wen-tau and Rockt{\"a}schel, Tim and Riedel, Sebastian and Kiela, Douwe},
  booktitle = {Advances in Neural Information Processing Systems},
  editor = {Larochelle, Hugo and Ranzato, Marc'Aurelio and Hadsell, Raia and Balcan, Maria-Florina and Lin, Hsuan-Tien},
  volume = {33},
  pages = {9459--9474},
  numpages = {16},
  year = {2020},
  publisher = {Curran Associates, Inc.},
  address = {Red Hook, NY, USA},
  url = {https://proceedings.neurips.cc/paper/2020/hash/6b493230205f780e1bc26945df7481e5-Abstract.html}
}

@inproceedings{sarthi2024raptor,
  title = {{RAPTOR}: Recursive Abstractive Processing for Tree-Organized Retrieval},
  author = {Sarthi, Parth and Abdullah, Salman and Tuli, Aditi and Khanna, Shubh and Goldie, Anna and Manning, Christopher D.},
  booktitle = {International Conference on Learning Representations},
  year = {2024},
  numpages = {22},
  address = {Vienna, Austria},
  publisher = {OpenReview.net},
  url = {https://proceedings.iclr.cc/paper_files/paper/2024/hash/8a2acd174940dbca361a6398a4f9df91-Abstract-Conference.html}
}

@misc{edge2024graphrag,
  title = {From Local to Global: A {Graph RAG} Approach to Query-Focused Summarization},
  author = {Edge, Darren and Trinh, Ha and Cheng, Newman and Bradley, Joshua and Chao, Alex and Mody, Apurva and Truitt, Steven and Metropolitansky, Dasha and Ness, Robert Osazuwa and Larson, Jonathan},
  year = {2024},
  eprint = {2404.16130},
  archivePrefix = {arXiv},
  primaryClass = {cs.CL},
  doi = {10.48550/arXiv.2404.16130},
  url = {https://arxiv.org/abs/2404.16130}
}

@misc{ming2026llmwiki,
  title = {Retrieval as Reasoning: Self-Evolving Agent-Native Retrieval via {LLM-Wiki}},
  author = {Ming, Haoliang and Li, Feifei and Wu, Xiaoqing and Que, Wenhui},
  year = {2026},
  eprint = {2605.25480},
  archivePrefix = {arXiv},
  primaryClass = {cs.CL},
  doi = {10.48550/arXiv.2605.25480},
  url = {https://arxiv.org/abs/2605.25480}
}

@inproceedings{trivedi2023ircot,
  title = {Interleaving Retrieval with Chain-of-Thought Reasoning for Knowledge-Intensive Multi-Step Questions},
  author = {Trivedi, Harsh and Balasubramanian, Niranjan and Khot, Tushar and Sabharwal, Ashish},
  booktitle = {Proceedings of the 61st Annual Meeting of the Association for Computational Linguistics (Volume 1: Long Papers)},
  pages = {10014--10037},
  year = {2023},
  address = {Toronto, Canada},
  publisher = {Association for Computational Linguistics},
  doi = {10.18653/v1/2023.acl-long.557},
  url = {https://aclanthology.org/2023.acl-long.557/}
}

@misc{stripelis2026federated,
  title = {Supercharging Federated Intelligence Retrieval},
  author = {Stripelis, Dimitris and Foley, Patrick and Naseri, Mohammad and Lindskog-M{\"u}nzing, William and Ng, Chong Shen and Beutel, Daniel Janes and Lane, Nicholas D.},
  year = {2026},
  eprint = {2603.25374},
  archivePrefix = {arXiv},
  doi = {10.48550/arXiv.2603.25374},
  url = {https://arxiv.org/abs/2603.25374},
  note = {Presented at the Amazon Trusted AI Symposium 2026}
}

@article{kruschwitz2017enterprise,
  author  = {Udo Kruschwitz and Charlie Hull},
  title   = {Searching the Enterprise},
  journal = {Foundations and Trends in Information Retrieval},
  volume  = {11},
  number  = {1},
  pages   = {1--142},
  year    = {2017},
  doi     = {10.1561/1500000053}
}

@inproceedings{yang2018hotpotqa,
  title     = {{HotpotQA}: A Dataset for Diverse, Explainable
               Multi-hop Question Answering},
  author    = {Yang, Zhilin and Qi, Peng and Zhang, Saizheng
               and Bengio, Yoshua and Cohen, William W.
               and Salakhutdinov, Ruslan
               and Manning, Christopher D.},
  booktitle = {Proceedings of the 2018 Conference on
               Empirical Methods in Natural Language Processing},
  year      = {2018},
  pages     = {2369--2380},
  address   = {Brussels, Belgium},
  publisher = {Association for Computational Linguistics},
  doi       = {10.18653/v1/D18-1259},
  url       = {https://aclanthology.org/D18-1259/}
}

@techreport{jansen2011cloud,
  author      = {Wayne Jansen and Timothy Grance},
  title       = {Guidelines on Security and Privacy in
                 Public Cloud Computing},
  institution = {National Institute of Standards and Technology},
  number      = {NIST SP 800-144},
  year        = {2011},
  doi         = {10.6028/NIST.SP.800-144}
}

@techreport{nist2020controls,
  author      = {{Joint Task Force}},
  title       = {Security and Privacy Controls for
                 Information Systems and Organizations},
  institution = {National Institute of Standards and Technology},
  number      = {NIST SP 800-53, Revision 5},
  year        = {2020},
  doi         = {10.6028/NIST.SP.800-53r5}
}

@inproceedings{sabt2015tee,
  author    = {Sabt, Mohamed and Achemlal, Mohammed
               and Bouabdallah, Abdelmadjid},
  title     = {Trusted Execution Environment:
               What It Is, and What It Is Not},
  booktitle = {2015 IEEE Trustcom/BigDataSE/ISPA},
  volume    = {1},
  pages     = {57--64},
  year      = {2015},
  publisher = {IEEE},
  address   = {Piscataway, NJ, USA},
  doi       = {10.1109/Trustcom.2015.357}
}

@article{soykan2022pets,
  author  = {Ustundag Soykan, Elif and Kara{\c{c}}ay, Leyli
             and Karako{\c{c}}, Ferhat and Tomur, Emrah},
  title   = {A Survey and Guideline on Privacy Enhancing
             Technologies for Collaborative Machine Learning},
  journal = {IEEE Access},
  volume  = {10},
  pages   = {97495--97519},
  year    = {2022},
  doi     = {10.1109/ACCESS.2022.3204037}
}

@inproceedings{chrapek2025confidential,
  author    = {Chrapek, Marcin and Copik, Marcin and Mettaz, Etienne and Hoefler, Torsten},
  title     = {Confidential {LLM} Inference: Performance and Cost Across {CPU} and {GPU} {TEEs}},
  booktitle = {2025 IEEE International Symposium on Workload Characterization (IISWC)},
  address   = {Piscataway, NJ, USA},
  pages     = {84--98},
  year      = {2025},
  publisher = {IEEE},
  doi       = {10.1109/IISWC66894.2025.00017}
}

@misc{nvidia2026confidential,
  author       = {{NVIDIA}},
  title        = {Deploying Proprietary Models Securely with
                  {NVIDIA} Confidential Computing on
                  Self-Hosted Virtual Machines},
  year         = {2026},
  howpublished = {NVIDIA Documentation},
  url          = {https://docs.nvidia.com/enterprise-reference-architectures/deploying-proprietary-models-confidential-compute-self-hosted-vms/latest/index.html},
  note         = {Accessed: October 14, 2026}
}

@inproceedings{morris2023embeddings,
  author    = {John X. Morris and Volodymyr Kuleshov
               and Vitaly Shmatikov and Alexander M. Rush},
  title     = {Text Embeddings Reveal (Almost) As Much As Text},
  booktitle = {Proceedings of the 2023 Conference on
               Empirical Methods in Natural Language Processing},
  year      = {2023},
  editor    = {Bouamor, Houda and Pino, Juan and Bali, Kalika},
  pages     = {12448--12460},
  address   = {Singapore},
  publisher = {Association for Computational Linguistics},
  doi       = {10.18653/v1/2023.emnlp-main.765}
}

@inproceedings{kwon2023efficient,
  author    = {Kwon, Woosuk and Li, Zhuohan and Zhuang, Siyuan
               and Sheng, Ying and Zheng, Lianmin and Yu, Cody Hao
               and Gonzalez, Joseph E. and Zhang, Hao and Stoica, Ion},
  title     = {Efficient Memory Management for Large Language
               Model Serving with {PagedAttention}},
  booktitle = {Proceedings of the 29th Symposium on Operating Systems Principles},
  editor    = {Flinn, Jason and Seltzer, Margo and Druschel, Peter
               and Kaufmann, Antoine and Mace, Jonathan},
  address   = {New York, NY, USA},
  pages     = {611--626},
  year      = {2023},
  publisher = {ACM},
  doi       = {10.1145/3600006.3613165},
  url       = {https://doi.org/10.1145/3600006.3613165}
}

@inproceedings{ho2020constructing,
  title     = {Constructing A Multi-hop {QA} Dataset for Comprehensive Evaluation of Reasoning Steps},
  author    = {Ho, Xanh and Duong Nguyen, Anh-Khoa and Sugawara, Saku and Aizawa, Akiko},
  editor    = {Scott, Donia and Bel, Nuria and Zong, Chengqing},
  booktitle = {Proceedings of the 28th International Conference on Computational Linguistics},
  address   = {Barcelona, Spain (Online)},
  month     = dec,
  pages     = {6609--6625},
  year      = {2020},
  publisher = {International Committee on Computational Linguistics},
  doi       = {10.18653/v1/2020.coling-main.580},
  url       = {https://aclanthology.org/2020.coling-main.580/}
}

@inproceedings{karpukhin2020dense,
  title = {Dense Passage Retrieval for Open-Domain Question Answering},
  author = {Karpukhin, Vladimir and Oguz, Barlas and Min, Sewon and Lewis, Patrick and Wu, Ledell and Edunov, Sergey and Chen, Danqi and Yih, Wen-tau},
  editor = {Webber, Bonnie and Cohn, Trevor and He, Yulan and Liu, Yang},
  booktitle = {Proceedings of the 2020 Conference on Empirical Methods in Natural Language Processing ({EMNLP})},
  address = {Online},
  month = nov,
  pages = {6769--6781},
  year = {2020},
  publisher = {Association for Computational Linguistics},
  doi = {10.18653/v1/2020.emnlp-main.550},
  url = {https://aclanthology.org/2020.emnlp-main.550/}
}

\end{document}